\documentclass[manuscript]{aomart}
\usepackage{amsmath,amssymb,amsthm,mathtools}
\usepackage{microtype}
\usepackage{enumitem}
\usepackage[T1]{fontenc}
\usepackage{hyperref}

\volumenumber{}
\publicationyear{}
\doinumber{}
\copyrightnote{}
\fancypagestyle{firstpage}{\fancyhf{}\fancyfoot[C]{\thepage}}

\numberwithin{equation}{section}

\newtheorem{proposition}{Proposition}[section]
\newtheorem{remark}[proposition]{Remark}
\newtheorem{corollary}[proposition]{Corollary}
\newcommand{\Ric}{\operatorname{Ric}}
\newcommand{\Rm}{\operatorname{Rm}}
\newcommand{\Area}{\operatorname{Area}}

\newcommand{\tr}{\operatorname{tr}}
\newcommand{\dd}{\,\mathrm{d}}

\title[Finite-time extinction and one-loop RG scales]{Finite-Time Extinction of Ricci Flow and One-Loop RG Scales in Nonlinear Sigma Models}
\author[R. Dhormare]{Rohit Dhormare}

\begin{document}

\begin{abstract}
We study finite-time extinction of Ricci flow and its relation to the one-loop renormalization-group evolution of nonlinear sigma models. Geometric extinction estimates are formulated in RG variables, with particular attention to their mathematical interpretation and perturbative limitations.
\end{abstract}
\maketitle

\vspace{0.5em}

\section{Introduction}

The renormalization-group (RG) evolution of the target metric in a two-dimensional nonlinear sigma model is closely related to Ricci flow. In a conventional normalization, the leading term in the beta function is proportional to the Ricci tensor. After a rescaling of RG time, the one-loop equation takes the form \cite{Friedan1980,Friedan1985}.
\begin{equation}
  \partial_t g_{ij}=-2\Ric_{ij}(g).
  \label{eq:ricci}
\end{equation}
Equation \eqref{eq:ricci} is an exact geometric evolution equation. Its identification with a sigma-model beta function, by contrast, is perturbative: it describes the leading term in the expansion in the sigma-model coupling, or equivalently in powers of $\alpha'\Rm$ in the target geometry.

The mathematical theory of Ricci flow contains finite-time extinction results for important classes of closed three-manifolds. Perelman's work and the subsequent estimates of Colding and Minicozzi establish finite extinction under topological hypotheses and provide quantitative estimates using a min-max width defined through sweepouts by two-spheres \cite{Hamilton1982,PerelmanSurgery,PerelmanExt,CM2005,CM2008,MorganTian}. It is natural to ask how these geometric results appear when the flow parameter is written as the RG time of a sigma model.

The purpose of this note is limited. We formulate the geometric evolution and the one-loop RG correspondence with consistent conventions, derive the surface-area law, and explain the three-dimensional width estimate in RG variables. We do not claim a new proof of the finite-extinction theorem. We also do not identify the three-dimensional width with a universally defined instanton action. Such an identification requires additional field-theoretic and topological input and fails as a general statement. In particular, the existence of a minimal two-sphere in a target does not by itself imply a topologically protected instanton sector.

The distinction between geometric extinction and physical mass generation is equally important. A finite-time singularity of the one-loop metric flow indicates that the perturbative geometric description reaches a regime where it cannot be trusted. It does not, by itself, establish the nonperturbative infrared spectrum of the sigma model. The discussion below keeps these statements separate.

\section{One-loop sigma-model flow and RG-time normalization}

Consider a two-dimensional Euclidean sigma model with worldsheet $\Sigma$ and target $(M,g)$, with action
\begin{equation}
 S[X;g]=\frac{1}{4\pi\alpha'}\int_\Sigma \dd^2x\,\sqrt{h}\,h^{ab}
 g_{ij}(X)\partial_aX^i\partial_bX^j.
 \label{eq:action}
\end{equation}
At one loop, in a scheme in which the leading metric beta function is written in Ricci form, the target metric obeys
\begin{equation}
 \frac{\partial g_{ij}}{\partial\ell}=-\alpha'\Ric_{ij}(g)+O(\alpha'^2\Rm^2),
 \label{eq:beta}
\end{equation}
where $\ell=\log(\Lambda/\mu)$ increases toward the infrared. The precise higher-order terms depend on the model and renormalization scheme; the leading Ricci term is the part used here.

At one loop define
\begin{equation}
 t=\frac{\alpha'}{2}\ell.
 \label{eq:time}
\end{equation}
Then \eqref{eq:beta}, with higher-loop terms omitted, becomes \eqref{eq:ricci}. If $g(t)$ has a finite maximal existence time $T$, the corresponding formal one-loop RG time is
\begin{equation}
 \ell_{\mathrm{ext}}=\frac{2T}{\alpha'}.
 \label{eq:ell-ext}
\end{equation}
This is a conversion of parameters, not a statement that the full quantum field theory ceases to exist at $\ell_{\mathrm{ext}}$.

For a target with characteristic squared length $r^2$, a typical dimensionless sigma-model coupling is proportional to $\alpha'/r^2$. As the target shrinks under \eqref{eq:ricci}, this coupling grows. The one-loop approximation is expected to fail when target curvatures in string units are no longer small, schematically when $\alpha'|\Rm|$ becomes order one. Thus a finite-time singularity of the one-loop geometric flow marks the breakdown of this perturbative description, rather than determining the nonperturbative endpoint.

\section{Closed surfaces: exact area evolution}

Let $(M^2,g(t))$ be a closed surface evolving by \eqref{eq:ricci}. The variation of the area element is
\begin{equation}
 \partial_t\dd A=-R\,\dd A,
 \label{eq:area-element}
\end{equation}
so that
\begin{equation}
 \frac{\dd A}{\dd t}=-\int_M R\,\dd A.
 \label{eq:area-derivative}
\end{equation}
In two dimensions, $R=2K$. The Gauss--Bonnet theorem gives
\begin{equation}
 \int_M K\,\dd A=2\pi\chi(M),
\end{equation}
and therefore
\begin{equation}
 \boxed{\frac{\dd A}{\dd t}=-4\pi\chi(M).}
 \label{eq:gb-area}
\end{equation}
Using \eqref{eq:time}, the area as a function of the one-loop RG parameter is
\begin{equation}
 \boxed{A(\ell)=A_0-2\pi\alpha'\chi(M)\ell.}
 \label{eq:area-rg}
\end{equation}
This is an exact identity along the two-dimensional Ricci flow, as long as the smooth flow exists. Its topological character follows from Gauss--Bonnet; it does not depend on how curvature is distributed over the surface.

For $M=S^2$, $\chi(S^2)=2$. The area reaches zero at
\begin{equation}
 T=\frac{A_0}{8\pi},\qquad
 \boxed{\ell_{\mathrm{ext}}=\frac{A_0}{4\pi\alpha'}.}
 \label{eq:sphere-ext}
\end{equation}
The smooth extinction statement for the two-sphere is part of the established theory of Ricci flow on surfaces \cite{HamiltonSurfaces,ChowSphere}. For a torus, $\chi=0$ and the area is constant. For a surface of genus greater than one, $\chi<0$ and the area increases under this unnormalised flow.

There is a useful sigma-model interpretation of the area normalization, but it must be stated with care. If a conformal harmonic map $X:S^2\to M$ covers a minimal two-sphere, its classical action is
\begin{equation}
 S[X;g]=\frac{\Area(X(S^2))}{2\pi\alpha'}.
 \label{eq:map-area}
\end{equation}
For the identity map from a two-sphere equipped with the target metric to itself, this expression is $A/(2\pi\alpha')$. In a target with an appropriate nontrivial $\pi_2$ sector, such maps can represent worldsheet instanton configurations \cite{Polyakov,BP}. However, the existence, stability, and topological protection of such configurations are separate questions. Equation \eqref{eq:area-rg} alone is an area-evolution identity; it is not a general theorem about instanton gases or mass generation.

\begin{corollary}
For an unnormalised Ricci flow on a closed two-sphere, the area-normalised quantity $A/(2\pi\alpha')$ decreases linearly with one-loop RG time:
\begin{equation}
 \frac{\dd}{\dd\ell}\left(\frac{A}{2\pi\alpha'}\right)=-2.
\end{equation}
The formal one-loop extinction time is one half of its initial value.
\end{corollary}

\section{Three-dimensional targets and the minimal-surface estimate}

Let $(M^3,g(t))$ be a closed three-manifold evolving by \eqref{eq:ricci}. The width used by Colding and Minicozzi is a min-max quantity associated with an admissible sweepout of the manifold by two-spheres. Its precise definition involves a specified sweepout class and the associated min-max theory; it is not defined for every three-manifold in an identical way. In this section we record the geometric estimate in the setting where such a width is available and the regularity and min-max hypotheses of the cited construction apply \cite{CM2005,CM2008}.

\subsection{Area variation of a minimal two-sphere}

Let $\Gamma\subset(M^3,g)$ be a smooth immersed minimal two-sphere, with unit normal $\nu$ and second fundamental form $A$. Under the metric evolution \eqref{eq:ricci}, the induced area element satisfies
\begin{equation}
 \partial_t\dd A=-\tr_{T\Gamma}\Ric\,\dd A
 =-[R-\Ric(\nu,\nu)]\,\dd A.
 \label{eq:min-area-var}
\end{equation}
Choose an orthonormal frame $e_1,e_2$ tangent to $\Gamma$. In dimension three,
\begin{equation}
 R=2(K_{12}+K_{1\nu}+K_{2\nu}),\qquad
 \Ric(\nu,\nu)=K_{1\nu}+K_{2\nu},
\end{equation}
where $K_{ab}$ denotes the sectional curvature of the plane spanned by the indicated frame vectors. Hence
\begin{equation}
 R-\Ric(\nu,\nu)=K_{12}+\frac12R.
 \label{eq:curvature-id}
\end{equation}
The Gauss equation gives
\begin{equation}
 K_\Gamma=K_{12}+\det A.
\end{equation}
Since $\Gamma$ is minimal, its principal curvatures are $k$ and $-k$, and thus $\det A=-|A|^2/2$. It follows that
\begin{equation}
 K_{12}=K_\Gamma+\frac12|A|^2,
\end{equation}
and consequently
\begin{equation}
 R-\Ric(\nu,\nu)=K_\Gamma+\frac12|A|^2+\frac12R.
 \label{eq:gauss-combined}
\end{equation}
Substitution into \eqref{eq:min-area-var}, followed by Gauss--Bonnet and $|A|^2\geq0$, yields
\begin{align}
 \frac{\dd}{\dd t}\Area(\Gamma)
 &=-\int_\Gamma\left(K_\Gamma+\frac12|A|^2+\frac12R\right)\dd A\\
 &\leq -4\pi-\frac12R_{\min}(t)\Area(\Gamma),
 \label{eq:min-sphere-est}
\end{align}
where $R_{\min}(t)=\min_M R(\cdot,t)$. This is the local geometric estimate that enters the width argument.

\subsection{Scalar-curvature lower bound}

In dimension three, scalar curvature evolves by
\begin{equation}
 \partial_tR=\Delta R+2|\Ric|^2.
\end{equation}
The pointwise inequality $|\Ric|^2\geq R^2/3$ implies
\begin{equation}
 \partial_tR\geq\Delta R+\frac23R^2.
\end{equation}
If $R_{\min}(0)\geq0$, the maximum principle preserves nonnegative scalar curvature. If instead $R_{\min}(0)=-\rho_0<0$, comparison with the solution of $y'=\frac23y^2$, $y(0)=-\rho_0$, gives
\begin{equation}
 R_{\min}(t)\geq-\frac{3}{2(t+C)},\qquad
 C=\frac{3}{2\rho_0}.
 \label{eq:scalar-lower}
\end{equation}
The inequality is understood in the usual barrier or lower-support sense for the spatial minimum.

\subsection{Width inequality and integrated bound}

Passing from the minimal-sphere estimate to the min-max width requires the width theory and the appropriate forward-difference interpretation of its time derivative. Under those hypotheses, the Colding--Minicozzi estimate takes the form
\begin{equation}
 D^+W(t)\leq -4\pi+\frac{3}{4(t+C)}W(t),
 \label{eq:width-ineq}
\end{equation}
where $D^+$ denotes the relevant upper forward derivative. If $R_{\min}(0)\geq0$, one has the sharper inequality
\begin{equation}
 D^+W(t)\leq-4\pi.
 \label{eq:width-nonneg}
\end{equation}
For completeness, the integration of \eqref{eq:width-ineq} is elementary. Set
\begin{equation}
 F(t)=W(t)(t+C)^{-3/4}.
\end{equation}
At times of differentiability, and in the corresponding upper-derivative sense more generally,
\begin{equation}
 D^+F(t)\leq-4\pi(t+C)^{-3/4}.
\end{equation}
Integration gives
\begin{equation}
 F(t)\leq F(0)-16\pi\left[(t+C)^{1/4}-C^{1/4}\right].
\end{equation}
Since $W(t)\geq0$, the right-hand side cannot remain positive beyond the time at which it reaches zero. Thus the width estimate supplies the upper bound
\begin{equation}
 \boxed{
 T\leq\left(C^{1/4}+\frac{W_0}{16\pi C^{3/4}}\right)^4-C,
 \qquad W_0=W(0).
 }
 \label{eq:width-time-bound}
\end{equation}
When $R_{\min}(0)\geq0$, equation \eqref{eq:width-nonneg} instead gives
\begin{equation}
 \boxed{T\leq\frac{W_0}{4\pi}.}
 \label{eq:width-time-nonneg}
\end{equation}
These are geometric upper bounds in the setting of the width construction. The finite-extinction theorem itself is a separate topological and analytic result; the differential inequality quantifies an extinction-time estimate once the relevant width is defined.

\begin{remark}
For a round three-sphere of radius $r_0$, the Ricci flow remains round and satisfies $r^2(t)=r_0^2-4t$. The great two-spheres have area $4\pi r^2$, so $W(t)=4\pi r^2(t)$ and the exact extinction time is $T=r_0^2/4=W_0/(16\pi)$. The general nonnegative-scalar-curvature estimate \eqref{eq:width-time-nonneg} gives $T\leq W_0/(4\pi)$, which is valid but not sharp in this example.
\end{remark}

\section{Translation into one-loop RG variables}

It is useful to express the width in dimensionless units by defining
\begin{equation}
 \mathcal{W}(\ell)=\frac{W(t(\ell))}{2\pi\alpha'},\qquad
 \ell_C=\frac{2C}{\alpha'}.
 \label{eq:dimensionless-width}
\end{equation}
The symbol $\mathcal W$ denotes a dimensionless geometric width. It is not, without further assumptions, an instanton action. Since $t=\alpha'\ell/2$, equation \eqref{eq:width-ineq} becomes
\begin{equation}
 \boxed{
 D^+\mathcal W(\ell)\leq-1+
 \frac{3\mathcal W(\ell)}{4(\ell+\ell_C)}.
 }
 \label{eq:rg-width}
\end{equation}
The explicit $\alpha'$ dependence has disappeared from the differential inequality; it remains in the initial dimensionless data and in $\ell_C$.

To integrate, define
\begin{equation}
 G(\ell)=\mathcal W(\ell)(\ell+\ell_C)^{-3/4}.
\end{equation}
Equation \eqref{eq:rg-width} implies
\begin{equation}
 D^+G(\ell)\leq-(\ell+\ell_C)^{-3/4}.
\end{equation}
Integrating from $0$ to $\ell$ gives
\begin{equation}
 G(\ell)\leq G(0)-4\left[(\ell+\ell_C)^{1/4}-\ell_C^{1/4}\right].
\end{equation}
Nonnegativity of the width therefore yields
\begin{equation}
 \boxed{
 \ell_{\mathrm{ext}}\leq\ell_C\left[
 \left(1+\frac{\mathcal W_0}{4\ell_C}\right)^4-1
 \right],\qquad \mathcal W_0=\mathcal W(0).
 }
 \label{eq:rg-ext-bound}
\end{equation}
If $R_{\min}(0)\geq0$, the simpler inequality \eqref{eq:width-time-nonneg} gives
\begin{equation}
 \boxed{\ell_{\mathrm{ext}}\leq\mathcal W_0.}
 \label{eq:rg-ext-nonneg}
\end{equation}
Equations \eqref{eq:rg-width}--\eqref{eq:rg-ext-nonneg} are the RG-variable form of the geometric width estimate. Their content is a bound on the one-loop parameter corresponding to the geometric extinction time, provided the width hypotheses hold. They do not establish that a quantum sigma model has a physical instanton of action $\mathcal W$, or that its mass gap is determined by this bound.

\section{Geometric extinction, strong coupling, and surgery}

Three notions must be distinguished.
\begin{enumerate}[label=(\roman*),leftmargin=2em]
 \item \textit{Geometric extinction.} A solution of the exact Ricci-flow equation may develop a finite maximal time, or in the three-dimensional surgery theory the evolving manifold may become extinct after the prescribed surgery procedure. These are statements in geometric analysis.
 \item \textit{Breakdown of the one-loop approximation.} In the sigma-model interpretation, increasing target curvature makes the expansion in $\alpha'\Rm$ unreliable. The one-loop metric equation then ceases to provide a controlled approximation. A finite-time singularity is evidence of this breakdown within the one-loop description.
 \item \textit{Nonperturbative infrared physics.} The existence of a mass gap, the spectrum, and the mechanism by which the infrared theory is completed are properties of the full quantum field theory. They cannot be deduced from a one-loop geometric singularity alone.
\end{enumerate}

In three dimensions, Ricci flow with surgery removes or replaces regions where curvature becomes large in order to continue the geometric analysis. No corresponding operation is defined by the ordinary Wilsonian RG of the sigma model. In particular, the surgery construction does not provide a prescription for continuing the quantum theory through strong coupling. A relation between geometric surgery and a field-theoretic continuation would require additional structures and an independent derivation. We leave that question open.

The topological hypothesis in the finite-extinction theorem also requires careful interpretation. The absence of aspherical prime summands is a condition in the topology of closed three-manifolds. It is not equivalent to the existence of topologically protected worldsheet instantons. For a target $S^3$, for example, $\pi_2(S^3)=0$, so there is no nontrivial $\pi_2$ class supporting a topologically protected two-dimensional sigma-model instanton, even though minimal two-spheres can occur as geometric min-max surfaces. Thus a min-max sphere and a topological instanton sector are distinct notions.

\section{Higher-loop terms and the dynamically generated scale}

The one-loop relation \eqref{eq:beta} does not remain exact once higher-loop corrections are included. Near a one-loop extinction singularity, curvature grows and the parameter $\alpha'|\Rm|$ eventually becomes order one. Consequently, the one-loop approximation cannot be extrapolated through the singular regime without additional control.

There is a further point concerning the relation between the one-loop RG time and a dynamically generated scale. Consider a dimensionless coupling $g(\mu)$ with beta function, in a fixed convention,
\begin{equation}
 \mu\frac{\dd g}{\dd\mu}=-b_0g^2-b_1g^3+O(g^4),\qquad b_0>0.
 \label{eq:generic-beta}
\end{equation}
At weak coupling, integration gives
\begin{equation}
 \log\frac{\mu}{\Lambda_{\mathrm{dyn}}}
 =\frac{1}{b_0g(\mu)}+
 \frac{b_1}{b_0^2}\log\bigl(b_0g(\mu)\bigr)+O(g(\mu)),
 \label{eq:scale-log}
\end{equation}
up to a convention-dependent additive constant. Equivalently,
\begin{equation}
 \boxed{
 \frac{\Lambda_{\mathrm{dyn}}}{\mu}
 =C\,\exp\!\left[-\frac{1}{b_0g(\mu)}\right]
 [b_0g(\mu)]^{-b_1/b_0^2}
 [1+O(g(\mu))],
 }
 \label{eq:dyn-scale}
\end{equation}
where $C$ depends on the scale convention and higher-order scheme choices. The power of the initial coupling is not a constant multiplicative correction independent of the coupling. In RG-time language, it contributes a logarithmic term in $g(\mu)$.

Accordingly, a statement of the form
\begin{equation}
 \ell_{\mathrm{true}}=\ell_{\mathrm{one\mbox{-}loop}}+O(1)
\end{equation}
 cannot be asserted in general. The two-loop beta function already shows why: the relation between the perturbative scale and the initial coupling contains a coupling-dependent prefactor; explicit higher-loop sigma-model calculations and exact mass-gap results provide model-specific context \cite{AFM,HN}. A quantitative comparison between a geometric extinction parameter and a physical mass scale must specify the model, coupling convention, higher-loop beta function, and nonperturbative definition of the scale. The geometric estimates derived above do not supply those additional data.

\section{Discussion and conclusions}

The one-loop sigma-model metric flow provides a direct way to express Ricci-flow evolution in RG variables. For closed surfaces, the area law follows immediately from the metric variation and Gauss--Bonnet. In particular, for a two-sphere the unnormalised Ricci flow has extinction time $T=A_0/(8\pi)$, corresponding to the formal one-loop RG time $\ell_{\mathrm{ext}}=A_0/(4\pi\alpha')$. This result is exact for the two-dimensional Ricci flow and is independent of the initial curvature distribution.

For three-dimensional targets, the minimal-surface variation formula and the scalar-curvature lower bound lead to the Colding--Minicozzi width inequality. We have displayed the geometric steps and translated the resulting estimate into the dimensionless RG variable. The resulting inequality bounds the parameter corresponding to geometric extinction when the relevant sweepout class and min-max hypotheses are satisfied. It is not a universal instanton-action bound.

The distinction between these geometric statements and physical conclusions is essential. A finite-time singularity of the one-loop target metric flow signals the loss of perturbative control; it does not by itself prove mass generation. The min-max width need not correspond to a topologically protected instanton, and Ricci-flow surgery has no established direct counterpart in the quantum sigma-model RG. Higher-loop corrections also prevent a general identification of the physical scale with the one-loop extinction parameter up to a coupling-independent $O(1)$ shift.

The mathematical correspondence remains useful as a way of organizing geometric information about the leading sigma-model RG flow. Further progress toward physical conclusions would require model-specific higher-loop analysis and an independent treatment of the nonperturbative infrared theory. In particular, a field-theoretic interpretation of three-dimensional width, and any relation between surgery and RG continuation, remain open questions rather than results of the present note.

\section*{Acknowledgements}
The author acknowledges the use of OpenAI tools for assistance with LaTeX formatting. The author reviewed the manuscript and takes responsibility for its mathematical and physical content.

\bigskip
\noindent\textbf{Author's affiliation}\par
\noindent Dr. Babasaheb Ambedkar Marathwada University, India.\par
\noindent Email: \texttt{dhormaretheoreticalphysics@proton.me}


\begin{thebibliography}{99}
\bibitem{Friedan1980} D. Friedan, Nonlinear models in $2+\epsilon$ dimensions, \emph{Phys. Rev. Lett.} \textbf{45} (1980) 1057.
\bibitem{Friedan1985} D. H. Friedan, Nonlinear models in $2+\epsilon$ dimensions, \emph{Ann. Phys.} \textbf{163} (1985) 318.
\bibitem{Hamilton1982} R. S. Hamilton, Three-manifolds with positive Ricci curvature, \emph{J. Differential Geom.} \textbf{17} (1982) 255.
\bibitem{PerelmanSurgery} G. Perelman, Ricci flow with surgery on three-manifolds, arXiv:math/0303109.
\bibitem{PerelmanExt} G. Perelman, Finite extinction time for the solutions to the Ricci flow on certain three-manifolds, arXiv:math/0307245.
\bibitem{CM2005} T. H. Colding and W. P. Minicozzi II, Estimates for the extinction time for the Ricci flow on certain $3$-manifolds and a question of Perelman, \emph{J. Amer. Math. Soc.} \textbf{18} (2005) 561.
\bibitem{CM2008} T. H. Colding and W. P. Minicozzi II, Width and finite extinction time of Ricci flow, \emph{Geom. Topol.} \textbf{12} (2008) 2537.
\bibitem{MorganTian} J. Morgan and G. Tian, \emph{Ricci Flow and the Poincar\'e Conjecture}, Clay Mathematics Monographs 3, 2007.
\bibitem{Polyakov} A. M. Polyakov, Interaction of Goldstone particles in two dimensions. Applications to ferromagnets and massive Yang--Mills fields, \emph{Phys. Lett. B} \textbf{59} (1975) 79.
\bibitem{BP} A. A. Belavin and A. M. Polyakov, Metastable states of two-dimensional isotropic ferromagnets, \emph{JETP Lett.} \textbf{22} (1975) 245.
\bibitem{HamiltonSurfaces} R. S. Hamilton, The Ricci flow on surfaces, in \emph{Mathematics and General Relativity}, Contemp. Math. 71, AMS (1988) 237.
\bibitem{ChowSphere} B. Chow, The Ricci flow on the $2$-sphere, \emph{J. Differential Geom.} \textbf{33} (1991) 325.
\bibitem{AFM} L. Alvarez-Gaum\'e, D. Z. Freedman and S. Mukhi, The background field method and the ultraviolet structure of the supersymmetric nonlinear $\sigma$-model, \emph{Ann. Phys.} \textbf{134} (1981) 85.
\bibitem{HN} P. Hasenfratz and F. Niedermayer, The exact mass gap of the $O(N)$ $\sigma$-model for arbitrary $N\geq3$ in $d=2$, \emph{Phys. Lett. B} \textbf{245} (1990) 529.
\end{thebibliography}
\end{document}